# Design and Evaluation of a Generative AI-Supported Feedback System in Electrical and Electronic Engineering

Hao Ni[1], Zi Wang[1], Lili Chen[1,2] and Gavin Buskes[1]
*The University of Melbourne[1] and Monash University[2]*
*Corresponding Author Email: lili.chen@monash.edu*

## ABSTRACT

### CONTEXT

Assessment and feedback are central to learning in engineering and mathematics, yet timely, detailed and consistent feedback is increasingly difficult to provide as STEM cohorts grow. Manual grading of multi-step problem-solving tasks is time-consuming and hard to scale, and conventional marking often fails to capture intermediate reasoning, partial understanding, or method-level errors. Recent generative Large Language Models (LLMs) show strong capabilities in symbolic reasoning and structured explanation, opening new opportunities for assessment support.

### PURPOSE OR GOAL

The goal of this practice-oriented project was to design, implement, and evaluate a deployable web-based system that uses pretrained LLMs to assess multi-step electrical engineering solutions against structured rubrics and to generate formative feedback comparable to human markers.

### APPROACH OR METHODOLOGY/METHODS

We developed a decoupled front-end/back-end system combining document processing, Optical Character Recognition (OCR), rubric-based grading, and a Human-In-The-Loop (HITL) review stage. Adopting a design-and-evaluation approach, the system was tested on a synthetic benchmark of 932 mock submissions spanning six engineering subject areas, four file formats, a full-exam scenario, and handwritten samples, graded by five GPT-5-series model versions. Accuracy was measured against human-reviewed judgements using a five-criterion, 100-point scheme, with a second marker independently re-scoring to reduce subjective bias.

### ACTUAL OR ANTICIPATED OUTCOMES

GPT-5-series models achieved grading accuracy generally exceeding 92.5%, with the strongest versions exceeding 96% when detailed rubrics were supplied. Accuracy was strongly influenced by rubric quality and input clarity, while processing time and cost varied markedly across model versions and did not improve monotonically with model capability. Considering accuracy, speed, and cost together, an intermediate version (GPT-5.4) provided the best practical balance. Generated feedback identified missing steps, method errors, and calculation mistakes, and the HITL stage allowed educators to correct scores and reference answers.

### CONCLUSIONS/RECOMMENDATIONS/SUMMARY

The study demonstrates the feasibility of integrating LLM grading, OCR, rubric parsing, and human moderation into a single deployable teaching-support workflow for engineering assessment. The system is best positioned as an assistant to, rather than a replacement for, human marking, particularly for complex diagrams and course-specific methods. Because it is rubric-driven, the workflow is transferable to other STEM subjects with a change of rubric and reference materials, though this transfer remains to be validated beyond the conditions tested here.

# Introduction

Assessment and feedback play a critical role in engineering and mathematics education, particularly in foundational subjects involving multi-step derivations and proofs. Timely, detailed, and consistent feedback helps students identify conceptual misunderstandings, correct procedural errors, and develop robust problem-solving skills. Decades of education research establish that feedback is among the most powerful influences on learning, but only when it is timely, specific, and oriented toward closing the gap between current and desired performance (Hattie & Timperley, 2007; Sadler, 1989), and that formative assessment of this kind improves outcomes (Black & Wiliam, 1998). Yet as STEM cohorts grow, providing high-quality personalised feedback at scale is constrained by limited teaching resources and the labour-intensive nature of manual grading.

Traditional assessment in Electrical and Electronic Engineering (EEE) relies heavily on model solutions and fixed marking criteria. While effective for evaluating final answers, these approaches often fail to capture intermediate reasoning, partial understanding, or method-level errors, leaving students with limited guidance on why a solution is incorrect or how to improve it. The same limitation arises in mathematics-intensive problems requiring detailed calculation and explanation.

Recent advances in generative LLMs create new opportunities to address these challenges, given their capabilities in natural-language understanding, symbolic reasoning, and structured explanation. This practice paper reports the design and evaluation of a generative AI-supported marking system for EEE assessments. Its value to engineering education practice is twofold. First, in terms of originality, it is a novel application in context: rather than testing a single capability in isolation, it integrates multi-format document processing, rubric structuring, reference-answer generation, multi-dimensional LLM grading, and human-in-the-loop moderation into one deployable teaching-support workflow. We applied it to multi-step EEE problem solving rather than the essay or short-answer tasks dominating prior work. Second, in terms of significance for practice, it offers educators concrete, transferable evidence on what works, namely the accuracy attainable. The model-selection trade-offs in accuracy, cost and time, and the conditions under which LLM grading can be trusted, together with our workflow provides an example that other courses and institutions can adapt. Because this evidence was obtained on a synthetic benchmark, its transferability should be read as indicative and conditional on the tested conditions rather than as established for new courses (see Limitations).

# Background and Related Work

Manual grading is time-consuming, difficult to scale, and often unable to provide timely and detailed feedback. In most engineering subjects, detailed feedback significantly improves student learning outcomes by helping learners identify misconceptions, improve understanding, and refine problem-solving strategies (Baral et al., 2024).

## Automated and LLM-based assessment

Early-LLM automated assessment systems relied on rule-based matching, keywords, and semantic-similarity methods suited to multiple-choice or short-answer items, but struggled with reasoning and open-ended problems (Zhao et al., 2025). They showed that separating responses into structured logical steps can improve grading reliability and feedback. Modern LLMs are better at contextual understanding, natural language reasoning, symbolic interpretation, and feedback generation. Studies report grading comparable to human markers in structured tasks, mathematical exercises, and circuit-analysis homework, where GPT-4o and Llama-3 followed multi-criterion rubrics and exceeded 80% accuracy under structured conditions ( Baral et al., 2024, Chen, Chow, et al., 2025, Chen, Qin, et al., 2025). Similar observations were reported by Huang (2026), who found that detailed rubric design significantly improved grading consistency and rubric adherence in LLM-based assessment systems.

## Feedback, human oversight and fairness

LLMs can generate qualitative feedback that identifies missing steps and misconceptions (Baral et al., 2024) and can support tutoring and engagement (Nikolic et al., 2026). However, fully automated grading raises reliability, fairness, and trust concerns; educators and students accept AI grading more readily when human oversight is employed (Chen, Chow, et al., 2025). Human-in-the-loop frameworks that combine AI preliminary marking with human moderation improve reliability and reduce unacceptable errors (Vanhoyweghen et al., 2026). Fairness studies caution that consistency varies with prompt and rubric design (Huang et al., 2026). Where GenAI is used in assessment, good practice is to keep a human in the loop to check its judgements (The University of Melbourne, 2026).

### Multimodal challenges, SoTL positioning and the practice gap

Engineering submissions are multimodal, containing handwriting, symbols, graphs and circuit diagrams, and OCR accuracy remains a key limitation that degrades downstream grading when recognition fails (Chen, Qin, et al., 2025). Across the studies reviewed here, these capabilities tend to be examined individually rather than together: rubric-based grading on circuit-analysis homework (Chen, Qin, et al., 2025), feedback generation on mathematics responses (Baral et al., 2024), essay scoring (Li & Liu, 2024), and human-in-the-loop moderation (Vanhoyweghen et al., 2026) are each evaluated on a single task or subject. Integrating these into one deployable workflow and evaluating it across multiple EEE subjects and submission formats has received comparatively little attention. This work treats the marking system not as an end in itself but as an intervention in assessment practice whose value lies in how it informs and transfers to teaching. The practice gap it addresses is therefore one of integration and deployability: educators need not another isolated proof of concept but evidence of how these capabilities behave together in an authentic grading workflow, and of the conditions under which the result can be adopted. This gap motivates the present system. Three questions guided the work: (Q1) can rubric-based LLM grading achieve accuracy consistent with human markers across diverse subjects and submission formats; (Q2) how are accuracy, cost, and processing time affected by model choice, rubric quality, and input quality; and (Q3) what workflow design enables human-in-the-loop to be retained in practice?

## System Design and Evaluation Method

### System overview

The system uses a decoupled architecture with a React/TypeScript front end for upload, grading-mode selection, result display, and client-side PDF export. The Python FastAPI back end performs file parsing, OCR, rubric structuring, LLM grading, and data aggregation, communicating via JSON over HTTP through an Nginx reverse proxy. Separating presentation from processing supports maintainability and future extension such as authentication, databases, and additional question types. The basic workflow (Figure 1) is as follows: users upload questions, student submissions, and grading criteria through the front end. Upon receiving the request, the back end performs file parsing, optical character recognition (OCR), rubric processing, and AI-based grading. Finally, the results are returned to the front end in a standard JSON format for display, manual modification, and report export.

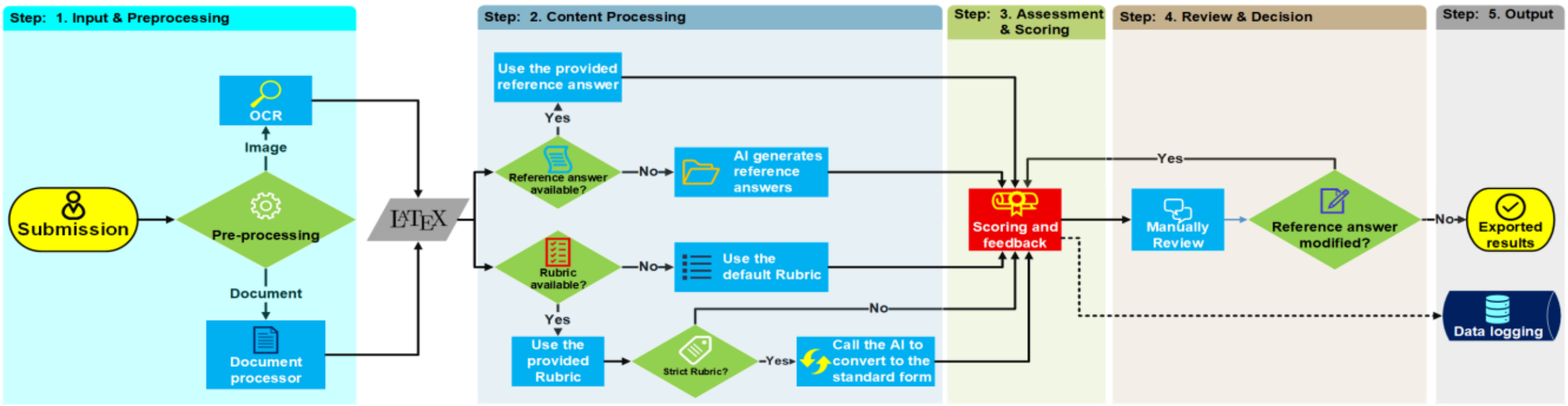

**Figure 1: Program Execution Flowchart**

## Document processing

Submissions up to 10 MB in image, PDF, DOCX and TXT formats are routed by designated role (questions or solutions) and format. Question files are parsed with an OpenAI vision model to preserve diagrams, axes, units, and formulae as structured text; student solutions are routed preferentially to the Mathpix engine for dense mathematical recognition, with direct text extraction for editable formats. This balances accuracy, latency, and API cost, at the expense of some loss of purely visual content such as hand-drawn figures, an accepted trade-off given the tested use cases. For full-exam grading, single-page cropping treats each page as one question to constrain prompt length and reduce cross-question interference.

## GenAI grading layer

The grader integrates the question text, student answer, reference answer and a structured rubric. Free-text rubrics are normalised into structured JSON to reduce interpretation drift. If no reference answer is supplied, one is generated under a controlled prompt requiring key steps, SI units, explicit assumptions, and no fabricated data, with a multi-tier fallback (comprehensive, simplified, and minimal prompts) and in-memory caching for batch consistency. The model returns an overall score, per-criterion sub-scores and per-criterion comments; a three-step fault-tolerant parser standardises variable JSON output. An asynchronous task pool with a concurrency limit of 10 accelerates batch and multi-page grading.

## Human-in-the-loop review

AI output is treated as preliminary: educators review and override sub-scores, feedback, and reference answers (Figure 2), with any edits to reference answers automatically triggering re-grading against the updated benchmark, creating a closed loop of AI grading, review, recalibration, and confirmation. Reports can be exported as a class grade list or as individual feedback reports, with optional inclusion of reference answers.

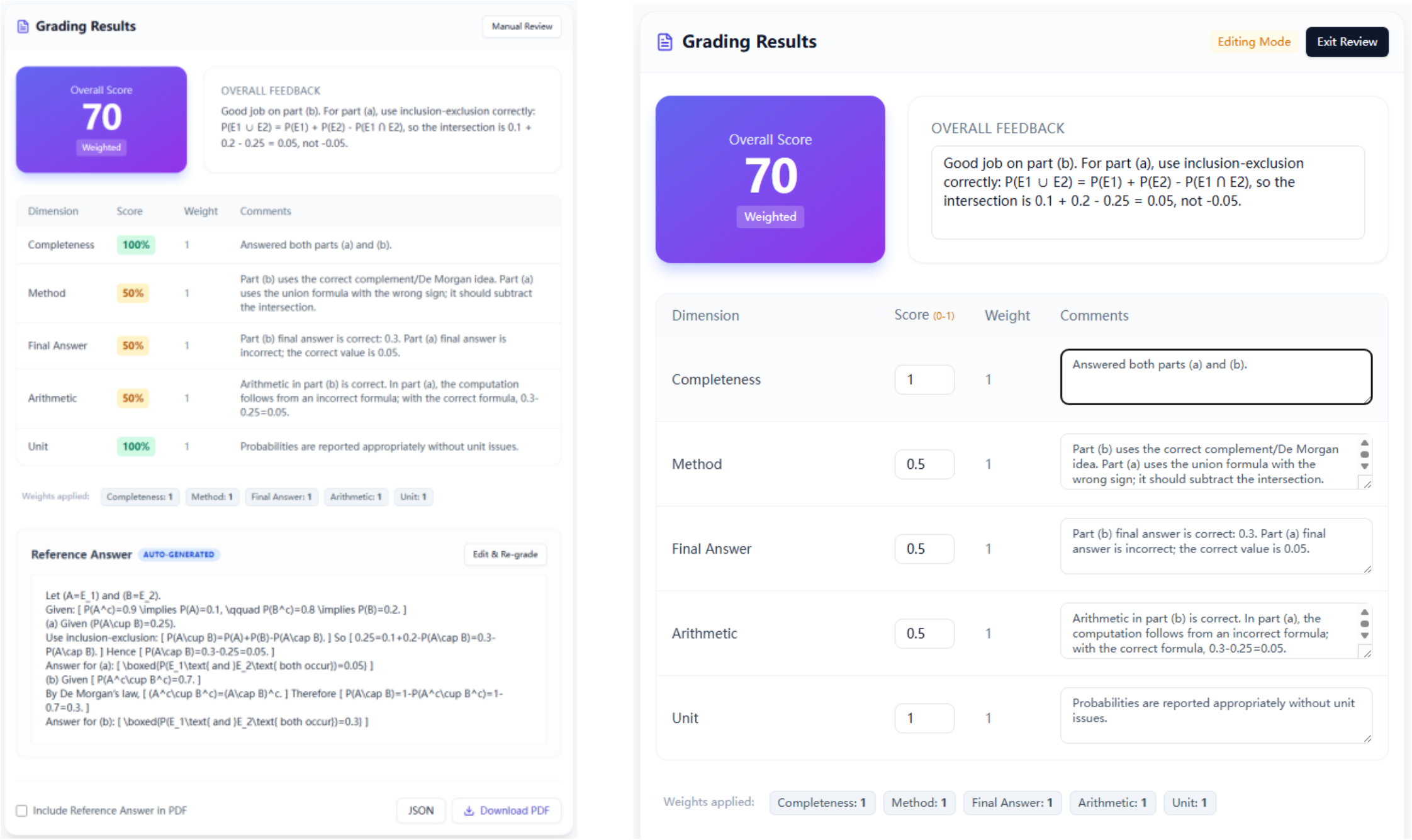

**Figure 2: Grading Result Human-In-The-Loop Review**

## Evaluation design

We adopted a design-and-evaluation methodology in which the artefact was assessed against human marking on a controlled benchmark. To protect intellectual property and student privacy, no real student scripts were used: questions and reference solutions were drawn from publicly available academic materials, mock student responses of varying correctness and handwritten samples were produced by the student team. The benchmark comprised 932 submissions. The regular question set held 28 publicly sourced questions across six EEE subject areas, yielding 910 submissions: Communication Systems (4 questions, 80 submissions), Electronic Circuit Design (4, 120), Power Engineering (5, 150), Probability and Random Models (5, 200), Semiconductor Devices (4, 120) and Signal Processing (6, 240). Adding one full exam (15 submissions) and seven handwritten samples gave 932 submissions in total, spanning four file formats (500 image, 160 DOCX, 160 PDF and 90 TXT files, plus 15 exam PDFs and 7 handwritten samples). Each question was graded by five model versions (GPT-5, 5.1- 5.5) using a five-criterion rubric (completeness, method accuracy, final-answer correctness, reasoning clarity and calculation accuracy) scored on five levels (0, 0.25, 0.5, 0.75 and 1.0).

Accuracy was evaluated at submission level against human-reviewed judgements on a 100-point scheme (20 points per criterion: 5 for the sub-score and 15 for the relevance and correctness of the associated comment), reflecting an emphasis on feedback quality rather than numerical agreement alone. Each AI output therefore received a graded score out of 100, rather than a binary correct/incorrect judgement, reflecting how closely the AI’s sub-scores and comments matched the human marker’s; the reported accuracy is the mean of these per-AI-output scores. Because reasoning quality is partly subjective, exact score matching was not required; instead, agreement with human marking expectations were assessed. To improve reliability, each question was graded over repeated tests, and a second team member independently re-scored the same AI output against the same rubric, and the two markers’ scores were averaged to form the reported accuracy. The second marker therefore provided a consistency check rather than replacing the first marker, forming a basic inter-rater check. A formal inter-rater reliability statistic was not computed, although differences between the two markers were small in practice and quantifying agreement is left to future work; this procedure mitigates single-marker bias and LLM output variability.

# Results

## Grading accuracy

GPT-5-series models showed strong performance on structured EEE and mathematics tasks, with accuracy generally exceeding 92.5% and GPT-5.5 frequently exceeding 96% under detailed rubrics (Figure 3). Newer versions showed improved rubric alignment, stronger contextual understanding and better detection of intermediate reasoning errors, for example, a correct method with a minor arithmetic slip from an incorrect formula applied from the outset. Accuracy was strongly influenced by rubric quality and input clarity: detailed rubrics improved consistency while poorly structured rubrics increased ambiguity, and OCR errors propagated into later stages of the grading pipeline. Power engineering recorded the lowest accuracy, as the models often struggled to interpret three-phase circuits and frequently dropped phase angles or units during calculation, as well as in open-ended design problems. Semiconductor devices recorded the highest accuracy, since those questions involved neither circuit interpretation nor open-ended design.

## Computational time and cost

On a single question with 20 submissions averaged over five tests, processing time and cost varied markedly and non-monotonically across versions (Table 1). GPT-5.0 was slowest and among the most expensive; GPT-5.1 was fastest and cheapest; GPT-5.2 and GPT-5.4 were moderate; and GPT-5.5 was slow and most expensive. Stronger reasoning models did not guarantee faster grading. Considering accuracy, speed and cost jointly, GPT-5.4 was selected for deployment, achieving accuracy close to GPT-5.5 at roughly one-third of the cost.

## Error analysis

Although accuracy was high, examining the cases where the system deviated is instructive, as these failures concentrated in advanced problems and complex diagrams and reveal the boundaries of current models. A detailed analysis of representative incorrect solutions (Table 2) shows that the errors were not random but fell into a small set of recurring categories: factual and arithmetic hallucination, conceptual deficits, mismatches with course-specific conventions, vision–symbol misalignment on circuit diagrams, and logical disconnects in multi-step proofs. In several cases a single early error, such as misreading a transistor symbol or selecting a non-standard constant, cascaded into the remaining steps. Among the representative cases, hallucination-type errors and image recognition occurred most often.

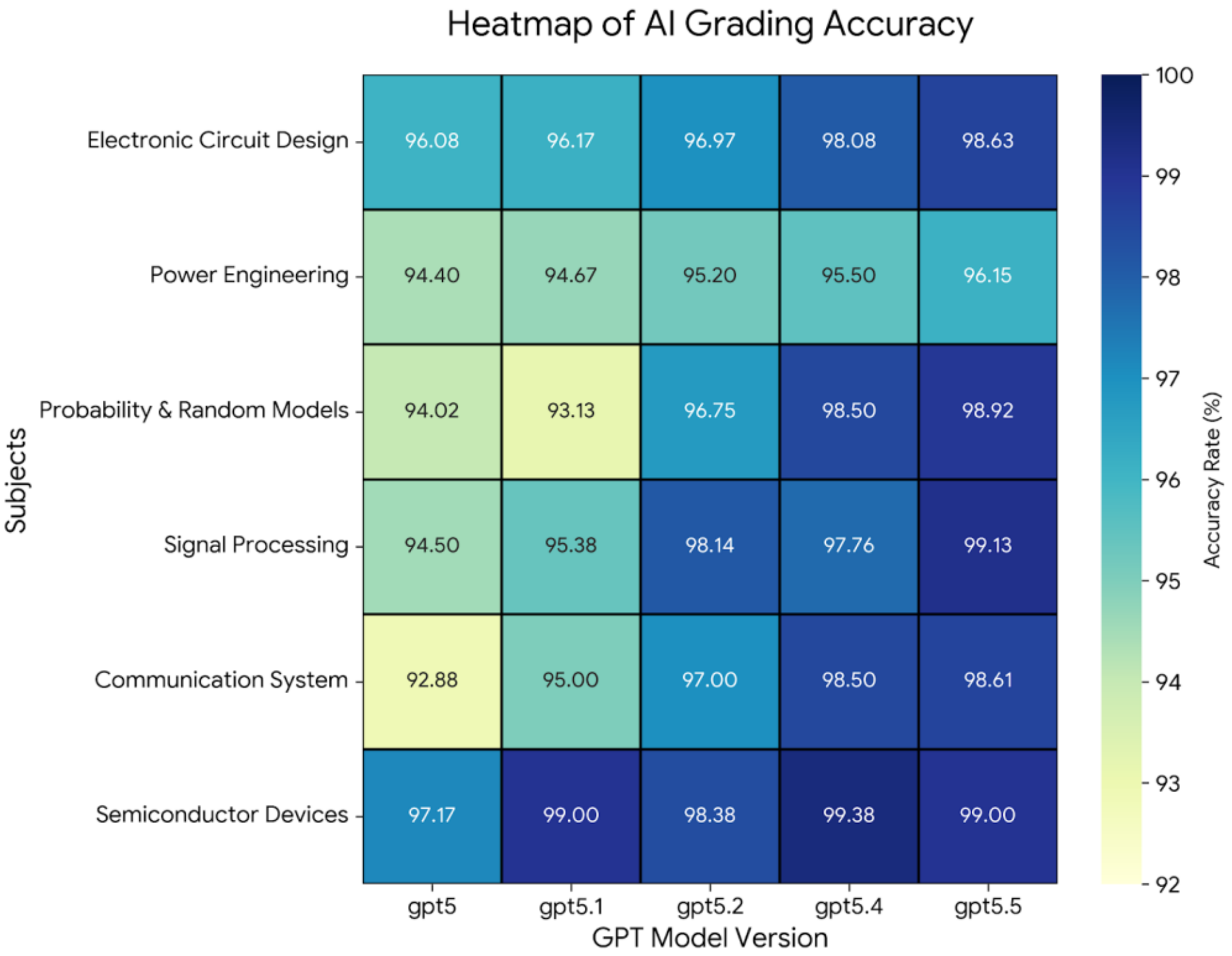

**Figure 3: Grading Accuracy of Different Subjects in Electrical Engineering**

**Table 1: Average grading time and cost per test (20 submissions, averaged over five tests)**

| Model | Average time per test (s) | Cost per test (US$) |
| --- | --- | --- |
| GPT-5.0 | 150.41 (7.52/submission) | 0.534 (0.027/submission) |
| GPT-5.1 | 45.20 (2.26/submission) | 0.154 (0.008/submission) |
| GPT-5.2 | 55.75 (2.79/submission) | 0.189 (0.009/submission) |
| GPT-5.4 | 56.64 (2.83/submission) | 0.178 (0.009/submission) |
| GPT-5.5 (reasoning) | 86.78 (4.34/submission) | 0.560 (0.028/submission) |

# Discussion

## Interpretation and contribution to practice

The findings indicate that modern GPT-5-series models can effectively support rubric-based assessment of multi-step EEE problems, consistent with circuit-analysis benchmarks (Chen, Qin, et al., 2025) and with the central role of rubric quality reported for automated feedback (Baral et al., 2024). The generated feedback identified missing steps, arithmetic mistakes and conceptual errors, aligning with evidence on the value of immediate, personalised feedback (Hattie & Timperley, 2007). Retaining human oversight addresses documented trust and reliability concerns (Chen, Chow, et al., 2025). The principal contribution is to move beyond isolated capability testing toward an integrated, deployable workflow, namely multi-engine document processing, structured rubric conversion with multi-tier reference-answer fallback, asynchronous batch scheduling, and HITL recalibration, evaluated across multiple subjects, formats, and model versions. For practice, the significance is that this yields usable guidance: educators gain an evidence-based picture of attainable accuracy, defensible model-selection trade-offs, and a workflow pattern that keeps teachers in control of final marks.

**Table 2: Typical Error Categories in AI-Generated Solutions**

| Error Category | Subject Area | Error Step | Error Analysis |
| --- | --- | --- | --- |
| Factual hallucination | Semiconductor devices (unit-cell parameters & doping) | Determining the number of atoms per unit cell (N_cell) | Failed to identify the standard body-centred cubic (BCC, 2 atoms) structure, instead fabricating a non-existent “8 corners, 1 body centre and 3 internal atoms” arrangement (5 atoms). This cascaded into the subsequent density and doping-concentration calculations. |
| Conceptual deficit | Semiconductor devices (laser absorption & heat generation) | Calculating heat generated by laser irradiation | Incorrectly equated “perfect quantum efficiency” with 100% energy conversion, ignoring carrier thermalisation, whereby high-energy electrons release phonons (heat) as they relax to the bottom of the conduction band. |
| Context mismatch | Semiconductor devices (MOSFET threshold voltage) | Selecting the metal–semiconductor work-function difference (Φ_MS) | The prompt referenced the Pierret textbook, but rather than using its preset chart value (−1.02 V) the model forced a manual approximation (−0.927 V) from basic constants, deviating in the final implanted-ion concentration. |
| Image recognition | Electronic circuit (CMOS bias calculation)/Power engineering (three-phase circuit) | Transistor-type/ three-phase circuit identification and equation formulation | Failed to recognise the gate “bubble” and V_DD source connection of the upper transistor, misidentifying a PMOS as an NMOS and producing physically absurd source–gate voltage (V_GS) equations/ failed to recognise the three-phase circuit. |
| Logical disconnect & procedural fabrication | Control system (mechanical-vibration block diagram) | Extracting transfer functions H(s), P(s), Q(s) | Ignored the signal flow and node labels, assigning values arbitrarily; to reach the required final formula it then abandoned its own transfer functions and brute-forced the original differential equations, giving a mathematically disconnected proof. |
| Calculation hallucination | Signal processing (bilinear transform) | Trigonometric calculation for bandwidth pre-warping Ωc | Evaluated tan(0.1024π) as 1/4 rather than the true 1/3; this small error blocked simplification of the later polynomials and led to a false “insufficient conditions” conclusion. |
| | Communication system (zero-forcing equaliser) | Solving the 3×3 system for tap coefficients $C_{-1}$, $C_0$, $C_1$ | Formulated the 3×3 zero-forcing system correctly but hallucinated the numerical solution (≈0.2198, 0.9719, 0.2100) instead of the true (0, 0.9804, 0.1961), causing a cascading failure in the residual-ISI computation. |

## Adaptability and transferability to other educational contexts

The system can be applied or adapted well beyond the EEE setting in which it was developed. Within engineering, the same five-criterion structure transfers directly to mechanical, civil, and chemical problem-solving tasks that share the multi-step, calculation-and-reasoning characteristics of the tested questions. More broadly, any quantitative or proof-based subject, such as physics, mathematics or parts of economics, could reuse the rubric-conversion and grading layers with only a change of reference materials. Adaptation is largely a matter of supplying a course-specific rubric and reference answers rather than re-engineering the system, which lowers the barrier for other educators to trial it. The HITL stage is the component most readily transferred, as it encodes a general principle, namely AI-drafted marks confirmed by a teacher, that applies regardless of subject. The decoupled architecture also supports institutional adaptation: the front end, grading models, or OCR engines can each be substituted (for example, an open-weight model for cost or data-sovereignty reasons) without redesigning the workflow.

### Conditions, constraints and enablers for adoption

Transfer is not unconditional, and the evidence points to several factors that govern whether adoption will succeed. The strongest enabler is rubric quality: detailed rubrics with explicit deduction triggers and acceptable alternative methods materially improved consistency, whereas vague criteria such as bare “completeness” produced unstable marks. Providing official reference answers is a second enabler, particularly for advanced problems where model-generated references can diverge from course conventions. The principal constraints are input quality: accuracy degrades on complex circuit diagrams, dense graphs, poor scans, and difficult handwriting, so the system is best suited, at present, to clearly structured, predominantly text-based submissions. Finally, organisational and ethical conditions matter: institutions must retain capacity for human review, secure API or model access consistent with data-privacy policies, and treat the tool as assistive rather than authoritative.

### Limitations

The system’s limitations broadly follow the order of its pipeline. First, image recognition degrades on complex circuit topologies, dense graphs, low-quality scans and poor handwriting, and because the stages are sequential, these recognition errors propagate downstream into reference-answer generation and scoring. Second, automated reference-answer generation can itself be incorrect on advanced calculations and may diverge from course-specific constants or methods, so official reference answers remain advisable for advanced problems. Third, grading consistency depends heavily on rubric quality. Abstract criteria such as completeness and clarity are interpreted less reliably and can be penalised across several dimensions at once. Finally, the evaluation used a synthetic benchmark, so the results evidence feasibility and preliminary performance rather than generalisability.

## Conclusions and Recommendations

This project designed and evaluated a deployable, cloud-based AI-assisted grading and feedback system for EEE assessment, integrating multi-format document processing, rubric structuring, reference-answer generation, multi-dimensional scoring, formative feedback, human-in-the-loop review, and report export. On accuracy (Q1), GPT-5-series models scored generally above 92.5%, and above 96% for stronger versions, under detailed rubrics; on trade-offs (Q2), accuracy, cost, and time varied non-monotonically, favouring an intermediate model and depending strongly on rubric and input quality; and on oversight (Q3), a closed-loop human-in-the-loop design, in which educators review, override and recalibrate AI-drafted marks and reference answers before release. The system performs most reliably for clearly structured, good-quality, text-based submissions and is best positioned as an assistant that augments rather than replaces educator judgement.

For educators considering adoption, we recommend four concrete actions: (1) provide detailed rubrics with explicit deduction triggers and accepted alternative methods; (2) provide official reference answers for advanced or course-specific problems rather than relying on generated ones; (3) select a mid-tier model and retain mandatory human review of AI-drafted marks before release; and (4) begin with clearly structured, text-based tasks before extending to diagram-heavy or handwritten work. Future work should pursue a multi-user architecture with authentication, role-based access and database storage for institutional deployment. We also need to improve human-computer interaction, input validation and export of mathematical notation. Validation on real, ethically approved and anonymised student work across more courses and question types is the most important next step to establish generalisability.

## Ethics Statement

Ethics approval was not required for this study in accordance with the University of Melbourne’s Human Research Ethics guidelines, as the research did not involve human participants.

## Copyright statement